\documentclass[aps,reprint,10pt,amsmath,amssymb,longbibliography]{revtex4-1}
\usepackage{graphicx}
\usepackage{bm}
\usepackage{color}
\usepackage[colorlinks=true,linkcolor=blue,citecolor=blue,urlcolor=blue]{hyperref}
\hypersetup{pdfauthor={Xiao-Lan Zong and Wei Song},pdftitle={Reversible Entanglement of Qubit--Qudit States}}

\newcommand{\Tr}{\operatorname{Tr}}

\newcommand{\supp}{\operatorname{supp}}

\newcommand{\ket}[1]{\lvert #1\rangle}
\newcommand{\bra}[1]{\langle #1\rvert}
\newcommand{\proj}[1]{\ket{#1}\bra{#1}}
\newcommand{\partitle}[1]{\emph{#1.}\ \ignorespaces}
\newcounter{theorem}
\newcounter{lemma}
\newcommand{\paperdoi}[2]{\href{https://doi.org/#1}{#2}}

\newcommand{\proofend}{\unskip\nobreak\hspace{0.6em}\hfill
  \mbox{\(\blacksquare\)}\par}
\begin{document}

\makeatletter
\let\auto@bib@innerbib\@empty
\let\write@bibliographystyle\relax
\makeatother

\title{Reversible Entanglement of Qubit--Qudit States}
\author{Xiao-Lan Zong}
\affiliation{School of Physics and Materials Engineering, Hefei Normal University,
Hefei 230601, China}

\author{Wei Song}
\email{wsong1@mail.ustc.edu.cn}
\affiliation{School of Physics and Materials Engineering, Hefei Normal University, Hefei 230601, China}

\begin{abstract}
Under what conditions can the two parties distill exactly as many Bell pairs from a mixed state as are needed to prepare that state?
For a qubit--qudit system, the necessary and sufficient condition for these two asymptotic rates to be equal is that there exists a projective measurement acting on the qudit of a single copy such that, when the measurement outcome is ignored, the original state remains unchanged, and every outcome of nonzero probability yields a pure entangled state except possibly one, which yields a separable state.
A product state may pass the projective test for the support of a Bell pair's qudit marginal with arbitrarily small positive probability, but with a fixed entanglement cost, it may still reduce the optimal distillation rate of the mixture formed by the two states.
For certain reversible states, regardless of which pure-state ensemble is chosen, the two parties cannot perfectly distinguish the pure states by local operations and classical communication without disturbing them.
\end{abstract}
\maketitle

\section{Introduction}
Let a quantum source distribute, with probability $p$, a Bell pair in levels $0,1$ to Alice and Bob, and with probability $1-p$, the state $\ket{02}$.
Bob can select all Bell pairs simply by measuring whether his system is in level $2$, without disturbing their states.
As the number of copies tends to infinity, the two parties can, on average, distill $p$ Bell pairs per copy, which {equals the asymptotic entanglement cost per copy}.

Now replace Bob's $\ket2$ in $\ket{02}$ by a superposition of $\ket2$ and $\ket1$.
The state produced by the quantum source is then
\begin{align}
 \rho_\theta&=p\proj{\Phi}+(1-p)\proj{v_\theta},\label{eq:example}\\
 \ket{\Phi}&=(\ket{00}+\ket{11})/\sqrt{2},\nonumber\\
 \ket{v_\theta}&=\ket 0(\cos\theta\ket 2+\sin\theta\ket 1),\nonumber
\end{align}
where $0<p<1$ and $0\le\theta\le\pi/2$.
The two state vectors are still orthogonal, and as $\theta$ varies, the spectrum of $\rho_\theta$ and Alice's reduced state both remain unchanged.
However, as long as $\theta>0$, Bob can no longer select the Bell pairs individually by the above measurement.
If two-way classical communication is allowed, can the two parties distill back all of the entanglement consumed in preparing the state by implementing collective operations on many copies?

For pure states, the asymptotic rates of entanglement concentration and entanglement dilution are the same and both equal the entropy of either party~\cite{BBPS}.
For mixed states, the distillable entanglement $E_{\mathrm D}$ may be smaller than the entanglement cost $E_{\mathrm C}$~\cite{BDSW,VidalCirac}.
From the decomposition given in Eq.~\eqref{eq:example} alone, we can only obtain $E_{\mathrm C}(\rho_\theta)\le p$.
For a qubit--qudit system, $E_{\mathrm C}$ can be obtained by minimizing the average entanglement over all pure-state decompositions of the single-copy state [see Eq.~\eqref{eq:cost}].
Entanglement distillation, by contrast, can involve joint operations on arbitrarily many copies.
We are interested in what requirements the equality of these two asymptotic rates imposes on the structure of the single-copy state.

In 1998, Horodecki et al.\ proved that a mixed state formed from a locally orthogonal pure-state ensemble is reversible.
They also conjectured that every reversible mixed state admits such a pure-state decomposition (see Conjecture~2 in Ref.~\cite{HHH}).
Yang and Chen studied a class of states formed by mixing pure entangled states, where each pure entangled component carries a separable tag and these tags can be distinguished by local operations and classical communication (LOCC)~\cite{YC}.
Vollbrecht, Werner, and Wolf determined which states in a family of symmetric states are reversible~\cite{VWW}.
In 2005, Livine and Terno~\cite{LT} gave a counterexample to the above conjecture.
However, for the mixed states of total angular momentum zero that they constructed, the pure-state components can still be perfectly distinguished by LOCC without disturbing them.
On this basis, they proposed that every reversible mixed state should admit a pure-state ensemble with this property.

Nondestructive discrimination allows one to determine which pure-state component was chosen during preparation.
Chitambar, Fortescue, and Hsieh~\cite{CFH} proved that a weaker condition suffices to guarantee reversibility.
Here the flag can also be generated by the protocol itself.
According to their definition, a state is called \emph{LOCC-flagged} if there exists a single-copy instrument implementable by LOCC such that, when the measurement outcome is ignored, the original state remains unchanged, and every publicly announced measurement outcome with nonzero probability corresponds to a pure state.
We allow the number of publicly announced measurement outcomes to be finite or countably infinite.
Later, Chitambar~\cite{Chit} described these flags as LOCC-distinguishable labels attached to the pure-state components, and posed the question of whether all reversible entangled states are LOCC-flagged.

This paper gives a complete classification of reversible qubit--qudit states and proves that every such state admits a flagging instrument in the sense of~\cite{CFH}.
The equality of the two asymptotic rates requires the state to have an exact direct-sum decomposition on the qudit side.
A single projective measurement on the single-copy state allows Bob to separate each pure entangled block individually.
The remaining block can be an arbitrary separable state.

For the state in Eq.~\eqref{eq:example}, we prove that as long as $\theta>0$, $E_{\mathrm D}<E_{\mathrm C}$.
When $\theta$ is positive and sufficiently small, the entanglement cost remains $p$, but the optimal distillation rate has already decreased.
Next, we replace the product state by a mixture of two nonorthogonal product states, with both states on Bob's side lying in the subspace spanned by levels $2,3$.
In this case, Bob can again extract all Bell pairs completely, yet the resulting $2\times4$ state does not even satisfy the weaker condition proposed by Livine and Terno~\cite{LT}.

\section{Reversible states}
Let $\dim\mathcal H_A=2$ and $\dim\mathcal H_B=d$, where $d\ge2$.
We consider the asymptotic rates achievable by two-way LOCC applied to multiple independent copies of the same quantum state, requiring that the error tend to zero as the number of copies increases and using no catalysts.
For exact interconversion between single-copy states, see~\cite{SZ}.
All entropies are measured in bits.
Let $\Phi$ denote the Bell vector in Eq.~\eqref{eq:example}.
For a unit vector $\psi$, write $\Psi=\proj{\psi}$ and $e(\psi)=S(\Tr_B\Psi)$.
The entanglement of formation and its regularization are, respectively,~\cite{BDSW,HHT}
\begin{align}
 E_{\mathrm F}(\rho)&=\min_{\sum_i p_i\Psi_i=\rho}\sum_i p_i e(\psi_i),\label{eq:roof}\\
 E_{\mathrm C}(\rho)&=\lim_{n\to\infty}\frac{1}{n}E_{\mathrm F}(\rho^{\otimes n}).\label{eq:regular}
\end{align}
Dong et al.\ proved that all two-qubit entangled mixed states are irreversible~\cite{Dong}.
For arbitrary $d$, Adesso and Fang~\cite{AF} and Goel~\cite{Goel} independently proved that, as long as one of the two pairs is a qubit--qudit system, $E_{\mathrm F}$ satisfies strong superadditivity, with no restriction on the other pair.
Zhen and Wang~\cite{ZW} proved that, in arbitrary dimensions, if the rank of the state is at most $2$, or if every vector in its support has Schmidt rank at most $2$, then $E_{\mathrm C}=E_{\mathrm F}$.
For a qubit--qudit system,
\begin{equation}
 E_{\mathrm C}(\rho)=E_{\mathrm F}(\rho)\qquad (\dim\mathcal H_A=2).
 \label{eq:cost}
\end{equation}
Indeed, strong superadditivity implies that for any other state $\sigma$, $E_{\mathrm F}(\rho\otimes\sigma)\ge E_{\mathrm F}(\rho)+E_{\mathrm F}(\sigma)$.
Taking the tensor product of optimal ensembles for the two states gives the reverse inequality.
Setting $\sigma=\rho^{\otimes(n-1)}$ and applying the equality repeatedly yields $E_{\mathrm F}(\rho^{\otimes n})=nE_{\mathrm F}(\rho)$; substituting this into Eq.~\eqref{eq:regular} gives Eq.~\eqref{eq:cost}.

We now determine under what conditions the collective distillation rate can attain the minimum average entanglement over pure-state decompositions of a single copy in Eq.~\eqref{eq:roof}.

\leavevmode\refstepcounter{theorem}\label{thm:reversible}%
\partitle{Theorem~\thetheorem}For a qubit--qudit state $\rho$, $E_{\mathrm D}(\rho)=E_{\mathrm C}(\rho)$ holds if and only if Bob's space admits an orthogonal decomposition $\mathcal H_B=B_0\oplus\cdots\oplus B_m$ such that
\begin{equation}
 \rho=q_0\sigma_0\ \oplus_B\
          \bigoplus_{k=1}^{m}q_k\proj{\phi_k}.
 \label{eq:form}
\end{equation}
For every $k\ge1$, $B_k$ is a two-dimensional subspace, and $\phi_k$ is a normalized entangled state vector on $A\otimes B_k$.
The numbers $q_k$ form a probability distribution, with $q_k>0$ for $k\ge1$.
If $q_0>0$, then $\sigma_0$ is a separable state on $A\otimes B_0$.
If $q_0=0$, the first term is omitted.
Unoccupied levels may be included in $B_0$; here $m=0$ is also allowed.
The common value of the two rates is
\begin{equation}
 E_{\mathrm D}(\rho)=E_{\mathrm C}(\rho)=\sum_{k=1}^m q_k e(\phi_k).
 \label{eq:rate}
\end{equation}

We first prove sufficiency.
Let $K_k=I_A\otimes P_{B_k}$, where $P_{B_k}$ is the orthogonal projection onto the subspace $B_k$.
By the direct-sum structure $\oplus_B$ on Bob's side in Eq.~\eqref{eq:form}, $\sum_k K_k\rho K_k=\rho$.
Bob measures which subspace his system lies in and announces the outcome.
For any given $\epsilon>0$, as $n$ tends to infinity, with probability tending to $1$, the numbers of pure entangled states $\phi_k$ ($k\ge1$) of each type obtained from $n$ copies of $\rho$ are all at least $n(q_k-\epsilon)$.
Applying entanglement concentration separately to each type of pure entangled state and then letting $\epsilon$ tend to zero attains the rate given in Eq.~\eqref{eq:rate}~\cite{BBPS}.
Decomposing the remaining separable part into a mixture of pure product states gives an upper bound on $E_{\mathrm F}$ whose value is exactly this rate.
Then $E_{\mathrm D}\le E_{\mathrm C}\le E_{\mathrm F}$ yields the required equality.

We now prove necessity.
Assume $E_{\mathrm D}=E_{\mathrm C}$; then Eq.~\eqref{eq:cost} implies $E_{\mathrm D}=E_{\mathrm F}$.
We will prove that if the local supports of the pure-state components do not satisfy the projection identity stated below, then discarding only part of the preparation-label information can lower the average mutual information of an optimal pure-state ensemble.

\subsection{Forgetting a preparation label}
For a state $\omega$, write $I(A:B)_\omega=S(\omega_A)+S(\omega_B)-S(\omega)$.
Consider all decompositions of $\rho$, where the components may also be mixed states.
For each decomposition, compute half the weighted average of the mutual information of the components, and then take the infimum over all decompositions, namely
\begin{equation}
 E_{\mathrm{sq}}^{\mathrm c}(\rho)=\frac12\inf_{\sum_l w_l\omega_l=\rho}
                 \sum_l w_l I(A:B)_{\omega_l}.
 \label{eq:csq}
\end{equation}
$E_{\mathrm{sq}}^{\mathrm c}$ is called classical squashed entanglement~\cite{Yang}.
Storing the label $l$ in a classical register allows the sum in Eq.~\eqref{eq:csq} to be written as a conditional mutual information.
If arbitrary quantum extensions are allowed, one obtains the squashed entanglement $E_{\mathrm{sq}}$, which is an upper bound on $E_{\mathrm D}$~\cite{CW}.
If the $\omega_l$ in Eq.~\eqref{eq:csq} are restricted to pure states, one obtains $E_{\mathrm F}$.
Therefore
\begin{equation}
 E_{\mathrm D}\le E_{\mathrm{sq}}\le E_{\mathrm{sq}}^{\mathrm c}\le E_{\mathrm F} .
 \label{eq:chain}
\end{equation}

Assume that $E_{\mathrm{sq}}^{\mathrm c}(\rho)=E_{\mathrm F}(\rho)$.
In Eq.~\eqref{eq:roof}, fix a finite optimal ensemble in which every component has positive weight.
By compactness and Carath\'eodory's theorem in finite-dimensional spaces, such an ensemble always exists.
Take part of each of the two components corresponding to two labels, merge them, and no longer distinguish their original labels; the resulting ensemble is still a decomposition allowed by Eq.~\eqref{eq:csq}.
For the above equality to hold, no such operation may decrease the original average.

\leavevmode\refstepcounter{lemma}\label{lem:projection}%
\partitle{Lemma~\thelemma}For every entangled state $\psi_i$ in the optimal ensemble, let $P_i$ be the orthogonal projection onto the support of $(\Psi_i)_B$.
Then
\begin{equation}
 (I_A\otimes P_i)\ket{x}
 =\langle \psi_i\mid x\rangle\ket{\psi_i}
 \quad\text{for every } x\in\supp\rho .
 \label{eq:projection}
\end{equation}
In other words, Bob only needs to test whether his system lies in the support of $(\Psi_i)_B$.
On the support of $\rho$, this local projection acts in the same way as the rank-one projection of the entire bipartite system onto $\psi_i$.

When $x=\psi_i$, the above identity clearly holds.
For arbitrary $j\ne i$, construct the mixed state
\begin{equation}
 \omega_u=(1-u)\Psi_i+u\Psi_j,\quad 0<u<1/2 .
 \label{eq:mixture}
\end{equation}
Let $a=\min(p_i,p_j)$, reduce the weights of the original two components by $a(1-u)$ and $au$, respectively, and then add $\omega_u$ with weight $a$.
In this way, all component weights remain nonnegative.
For $R=A,B,AB$, let $\chi_R$ denote the Holevo information of the binary ensemble formed by these two states on system $R$,
\begin{equation}
 \chi_R=S((\omega_u)_R)-(1-u)S((\Psi_i)_R)
                        -uS((\Psi_j)_R).
 \label{eq:holevo}
\end{equation}
Expanding the three entropy terms in $I(A:B)_{\omega_u}$ allows one to compute the change in the objective function.
Using the fact that the original two components are pure states then gives
\begin{equation}
 E_{\mathrm F}(\rho)-E_{\mathrm{sq}}^{\mathrm c}(\rho)\ge
 \frac a2\big(\chi_{AB}-\chi_A-\chi_B\big).
 \label{eq:loss}
\end{equation}

Fix $\psi_i$ and $\psi_j$, and let $u$ tend to zero.
For each system $R$, the term of order $u\log_2(1/u)$ depends on the weight of $(\Psi_j)_R$ outside the support of $(\Psi_i)_R$.
On $AB$ and $B$, these two weights are, respectively,
\begin{align}
 r&=1-|\langle \psi_i\mid \psi_j\rangle|^2,\nonumber\\
 b&=\|[I_A\otimes(I_B-P_i)]\psi_j\|^2 .
 \label{eq:rb}
\end{align}
On $A$, the corresponding weight is zero.
This is precisely where the proof uses the fact that Alice's system is a qubit.
The support of any entangled pure state on Alice's side occupies her entire space.

Specifically, $\omega_u$ has at most two nonzero eigenvalues, which may be denoted by $1-z$ and $z$, where $z(1-z)=u(1-u)r$ and $z\le u$.
Therefore $\chi_{AB}=h_2(z)=ru\log_2(1/u)+O(u)$, where $h_2$ is the binary entropy.
On $A$, since entropy is differentiable at a full-rank marginal, $\chi_A=O(u)$.
On $B$, pinching with respect to $P_i$ and $I_B-P_i$ cannot decrease the entropy of $(\omega_u)_B$.
The resulting two blocks have weights $1-ub$ and $ub$, respectively.
After normalization, the first block differs from a state that is full-rank on the subspace corresponding to $P_i$ only by $O(u)$.
The second block comes entirely from $\Psi_j$, so its rank is at most $2$, and the entropy of the normalized block is at most $1$ bit.
Thus
\begin{equation}
 \chi_B\le h_2(ub)+O(u)=bu\log_2(1/u)+O(u).
 \label{eq:bob}
\end{equation}
Blocks of zero weight are omitted.
Let $Q_i=I_A\otimes P_i$.
Since $Q_i\psi_i=\psi_i$, $Q_i-\Psi_i$ is also an orthogonal projection.
In the above lower bound on $\chi_{AB}-\chi_A-\chi_B$, the coefficient of the $u\log_2(1/u)$ term is
\begin{align}
 \Delta&=r-b=\bra{\psi_j}(Q_i-\Psi_i)\ket{\psi_j}\nonumber\\
 &=\|(Q_i-\Psi_i)\psi_j\|^2 .
 \label{eq:defect}
\end{align}
For input state $\psi_j$, $\Delta$ represents the probability of first passing Bob's support test and then failing the joint test for $\psi_i$.
If $\psi_j\perp\psi_i$, then $\Delta$ is exactly the probability $1-b$ of passing Bob's test.

If $\Delta>0$, then for sufficiently small $u$ the logarithmic term dominates.
By Eq.~\eqref{eq:loss}, this contradicts $E_{\mathrm{sq}}^{\mathrm c}=E_{\mathrm F}$.
Choosing a specific value of $u$ appropriately also yields an explicit positive lower bound on the difference [see Eq.~\eqref{ap:eq:gap} in Appendix~\ref{app:loss}].
Therefore, for every $j$ we have $(Q_i-\Psi_i)\psi_j=0$.
Since these vectors $\psi_j$ span $\supp\rho$, the lemma is proved.\proofend

\subsection{Overlapping local supports}
Even in an optimal ensemble, the states corresponding to different preparation labels need not be orthogonal.
A simple example is the tensor product of a Bell pair with a mixed state on Bob's side.
To obtain mutually orthogonal blocks, we group the entangled components according to their qubit marginals on Alice's side.

If $\psi_j$ is a product vector, then taking $x=\psi_j$ in Eq.~\eqref{eq:projection}, the Schmidt rank of the left-hand side is at most $1$, whereas the right-hand side, as long as it is nonzero, has Schmidt rank $2$.
Therefore, the supports on $B$ of product-state components and entangled-state components are mutually orthogonal.

For any two entangled components, let $\tau_i=\Tr_B\Psi_i$ and $\tau_j=\Tr_B\Psi_j$.
Since $\bra{\psi_i}Q_i=\bra{\psi_i}$, we can insert $Q_i$ on the right of $\ket{\psi_j}\!\bra{\psi_i}$, and then use the fact that $Q_i$ acts only on $B$ to move it to the left under $\Tr_B$.
Applying Lemma~\ref{lem:projection} gives the first equality below; interchanging $i,j$ and taking the adjoint gives the second equality,
\begin{align}
 \Tr_B\ket{\psi_j}\!\bra{\psi_i}
   &=\langle \psi_i\mid \psi_j\rangle\tau_i\nonumber\\
   &=\langle \psi_i\mid \psi_j\rangle\tau_j .
 \label{eq:cross}
\end{align}
If $\tau_i\ne\tau_j$, then the inner product $\langle \psi_i\mid \psi_j\rangle$ must be zero, and hence the operator on the left-hand side is also zero.
Choose an orthonormal basis on $A$, and expand $x$ and $y$ in this basis, with the expansion coefficients being vectors on $B$.
The matrix elements of $\Tr_B\ket y\!\bra x$ are exactly the inner products between these two sets of coefficient vectors.
Therefore, this operator is zero if and only if the supports of $x$ and $y$ on $B$ are mutually orthogonal.

It follows that entangled components with different qubit marginals occupy mutually orthogonal subspaces on $B$.
For a given full-rank marginal $\tau$, denote by $V_\tau$ the subspace spanned by all components satisfying $\tau_i=\tau$.
Using the conjugate linearity in $x$ and linearity in $y$ of both sides of Eq.~\eqref{eq:cross}, we obtain
\begin{equation}
 \Tr_B\ket y\!\bra x=\langle x\mid y\rangle\tau,\qquad x,y\in V_\tau .
 \label{eq:span}
\end{equation}
Diagonalize $\sum_{i:\tau_i=\tau}p_i\Psi_i$ within $V_\tau$.
Regardless of which orthonormal eigenbasis of this operator on $V_\tau$ is chosen, every basis vector has marginal $\tau$, and different basis vectors occupy mutually orthogonal two-dimensional subspaces on $B$.
Therefore, degeneracies of eigenvalues within a group do not affect the above conclusion.
If one diagonalizes the whole $\rho$ directly, then when eigenvalues from different groups happen to coincide, the chosen eigenvectors may mix components from different groups.

Equivalently, on Bob's side, the subspace occupied by each group can be regarded as the tensor product of a qubit and a local auxiliary system.
In this representation, the state corresponding to each group is the tensor product of a fixed pure entangled state and a state of the auxiliary system~\cite{BP,GG} (see Appendix~\ref{app:marginal}).
The differences among components within the same group lie only in the state of the auxiliary system.
If there are also product-state components, they form a separable block on the orthogonal complement of the above subspaces.
This proves Eq.~\eqref{eq:form}.\proofend

By Eq.~\eqref{eq:chain}, either of the two equalities $E_{\mathrm{sq}}=E_{\mathrm F}$ and $E_{\mathrm{sq}}^{\mathrm c}=E_{\mathrm F}$ is equivalent to Eq.~\eqref{eq:form}.

\section{Local readout}
If Bob's measurement outcome corresponds to the separable block in Eq.~\eqref{eq:form}, he randomly selects a pure product state according to the probability distribution given by a pure product-state decomposition of $\sigma_0$, and communicates its label to Alice.
The two parties then prepare this pure product state.
Averaging over all outcomes still yields $\rho$.
Conversely, using a flagging instrument~\cite{CFH} yields a pure-state ensemble of $\rho$ whose average entanglement is both an upper bound on $E_{\mathrm F}$ and a distillation rate achievable by entanglement concentration.
Therefore, for qubit--qudit systems, reversibility is equivalent to LOCC flagging.

If the preparation label must be read out without disturbing the pure-state components, the condition becomes stronger~\cite{HHH,LT,Cornelio}.
In Eq.~\eqref{eq:example}, take $p=1/2$ and $\theta=0$.
Now add a fourth level to Bob's system, and let the quantum source, on the branch preparing a product state, send $\ket u=\ket{02}$ or $\ket v=(\ket0+\ket1)(\ket2+\ket3)/2$ with equal probability.
Bob only needs to test whether his system lies in the subspace spanned by levels $0,1$; he can still extract all Bell pairs, obtaining on average $1/2$ ebit per copy, which is exactly the preparation cost.

However, no matter how this state is decomposed into a mixture of pure states, perfect nondestructive discrimination of the pure-state components cannot be achieved by LOCC.
Since $\langle u\mid v\rangle=1/2$, the three nonzero eigenvalues of this state are $1/2,3/8,1/8$, which are pairwise distinct.
Pure states that can be perfectly distinguished must be pairwise orthogonal, so the spectral ensemble is the only candidate.
In this decomposition, the separable block has a maximally entangled eigenstate $\ket u-\ket v$, whose weight in the whole mixed state is $1/8$.
If the label could be read out without disturbing the state, then from just the two components $\Phi$ and $\ket u-\ket v$, the two parties could distill, on average, at least $5/8$ ebit per copy, exceeding the preparation cost (see Appendix~\ref{app:readout}).
This counterexample refutes the conjecture on nondestructive readout proposed by Livine and Terno in 2005~\cite{LT}, and hence also refutes the conjecture on locally orthogonal decomposition proposed by Horodecki et al.\ in 1998~\cite{HHH}.

For states with the structure in Eq.~\eqref{eq:form}, throughout the entire preparation and distillation process only classical messages from Bob to Alice are needed. During entanglement concentration, Bob announces the block labels and the outcomes of the Schmidt projections~\cite{BBPS}. During entanglement dilution, Bob teleports to Alice the part of the compressed quantum system that belongs to her.

The same distillation rate can also be achieved by first sending one message from Bob to Alice and then using one-way hashing from Alice to Bob. Bob only needs to tell Alice whether the pair lies in the separable block, requiring at most one bit per copy.
If it lies in this block, the two parties replace it by a preselected pure product state on $A\otimes B_0$.
The measurement record is then discarded.
Since the blocks are mutually orthogonal on Bob's side, the entropy of the label cancels exactly when computing $I(A\rangle B)=S(B)-S(AB)$, leaving precisely the sum in Eq.~\eqref{eq:rate}.
This is also the maximum coherent information achievable by deterministic LOCC on a single copy (see Appendix~\ref{app:coherent}).
Indeed, for any such channel $\Lambda:AB\to A'B'$, the hashing bound~\cite{DW} and the monotonicity of $E_{\mathrm D}$ under LOCC give
$I(A'\rangle B')_{\Lambda(\rho)}\le E_{\mathrm D}(\Lambda(\rho))\le E_{\mathrm D}(\rho)$.

Even when Bob's system is only a qutrit, a message from him may be indispensable.
In Eq.~\eqref{eq:example}, take $p=1/2$ and $\theta=0$; using only one-way hashing from Alice to Bob already distills, on average, $1/2$ ebit per copy.
Now replace Alice's $\ket0$ in the product-state branch by a maximally mixed qubit; this yields the Choi state $\rho_{\mathrm{er}}$ of the qubit erasure channel with erasure probability $1/2$~\cite{BDS}.
If only messages from Bob to Alice are allowed, the preparation cost and the distillation rate are still both $1/2$ ebit per copy.
If only messages from Alice to Bob are allowed, the distillation rate is zero (see Appendix~\ref{app:direction}).

\section{Consequences}
Each entangled block occupies two levels of $B$ and contributes $1$ to the rank of $\rho$.
Therefore, every reversible entangled state satisfies
\begin{equation}
 \operatorname{rank}\rho\le m+2(d-2m)=2d-3m\le 2d-3 .
 \label{eq:rank}
\end{equation}
This upper bound is attained by taking a single entangled block and, when $d>2$, choosing the remaining part to be a full-rank separable state. When $d=2$, all entangled mixed states are irreversible~\cite{Dong}.

\subsection{A qubit--qutrit cost threshold}
When $d=3$, a reversible entangled mixed state has only one pure entangled block, and the remaining part must have the form $\sigma_0=\sigma_A^{(0)}\otimes\proj{b}_B$, where $\sigma_A^{(0)}$ is some qubit state.
In Eq.~\eqref{eq:example}, the range of $\rho_\theta$ contains only one product ray, namely the ray spanned by $v_\theta$.
Indeed, for any superposition of $\Phi$ and $v_\theta$, as long as the coefficient of $\Phi$ is nonzero, expanding in Alice's computational basis shows that both coefficient vectors on $B$ are nonzero, and only the first vector contains a $\ket0_B$ component.
A single product ray cannot span the entire range, so $\rho_\theta$ is entangled.
If $\rho_\theta$ were reversible, its orthogonal blocks could only consist of $v_\theta$ and the orthogonal vector $\Phi$, even when $p=1/2$.
However, projecting Bob's system onto the subspace spanned by levels $0,1$ turns $v_\theta$ into $\sin\theta\ket{01}$.
Therefore, for every $\theta>0$, we have $E_{\mathrm D}(\rho_\theta)<E_{\mathrm C}(\rho_\theta)$.

To determine which rate changes, take a unit vector $x=\alpha\Phi+\beta v_\theta$ and let $t=|\alpha|^2$.
Then
\begin{equation}
 4\det(\Tr_B\proj x)=t^2+2t(1-t)\cos^2\theta .
 \label{eq:det}
\end{equation}
When $\theta\le\pi/4$, the right-hand side above is at least $t$.
Let $\lambda$ be any eigenvalue of $\Tr_B\proj x$; then $e(x)=h_2(\lambda)\ge4\lambda(1-\lambda)\ge t$.
In any pure-state decomposition of $\rho_\theta$, the average value of $t$ is $p$, and the decomposition used by the quantum source attains exactly this lower bound.

Even when $\theta$ exceeds $\pi/4$, the decomposition used by the quantum source remains optimal within a certain range.
The corresponding critical angle is implicit in the phase diagram of axially symmetric qubit channels~\cite{HU} and in the criterion for vertical measurements to be optimal on two-qubit $X$ states~\cite{SS}.
In Appendix~\ref{app:threshold}, we directly prove that as long as $\theta$ does not exceed this critical angle, including the case where it equals the critical angle, the decomposition used by the quantum source attains $E_{\mathrm F}$.
Beyond this critical angle, one can find an ensemble consisting of three pure states whose average entanglement is smaller.
Combining this with Eq.~\eqref{eq:cost}, we obtain, for every $0<p<1$,
\begin{equation}
 E_{\mathrm C}(\rho_\theta)=p\quad\Longleftrightarrow\quad \sin^2\theta\le\ln 2 .
 \label{eq:threshold}
\end{equation}
Throughout the range $0<\sin^2\theta\le\ln2$, the preparation cost remains unchanged, and the gap between the two rates comes entirely from the decrease in the distillation rate.
Equation~\eqref{ap:eq:sourcegap} gives a lower bound on $p-E_{\mathrm D}(\rho_\theta)$.
As $\theta\to0$, this loss tends to zero.

\subsection{The support of the entangled blocks}
Let $N$ be the orthogonal projection onto the subspace corresponding to the negative eigenvalues of $\rho^{T_A}$.
After partial transposition, the separable block in Eq.~\eqref{eq:form} has no negative eigenvalues, while each pure entangled block $k$ produces exactly one negative eigenvalue, whose corresponding eigenvector is maximally entangled on $A\otimes B_k$.
Therefore, for every reversible state, we have
\begin{equation}
 2\Tr_A N=\sum_{k=1}^m P_{B_k},\qquad \operatorname{rank} N=m .
 \label{eq:neg}
\end{equation}
Using Eq.~\eqref{eq:neg}, one can directly and uniquely determine from $\rho^{T_A}$ the total subspace occupied by all entangled blocks on $B$, without optimizing over pure-state decompositions.
Appendix~\ref{app:tests} gives the full criterion, including the separability condition on the orthogonal complement.

\section{Discussion}
For entanglement dilution and entanglement distillation, we require only that the error tend to zero as the number of copies tends to infinity. However, for qubit--qudit systems, the equality of the two asymptotic rates requires the single-copy state to have the exact decomposition in Eq.~\eqref{eq:form}. As long as no such decomposition exists, even if unrestricted two-way LOCC is allowed, the entanglement loss per copy remains strictly positive.

Bob must be able to separate each pure entangled block individually.
When $p=1/2$, the two quantum sources discussed above differ only in the branch preparing the product state.
In Eq.~\eqref{eq:example}, the probability that the product state passes Bob's test on levels $0,1$ is $\sin^2\theta$.
For the ensemble used by the quantum source, this probability is exactly $\Delta$ in Eq.~\eqref{eq:defect}, and this ensemble remains optimal within the critical value given by Eq.~\eqref{eq:threshold}.
For the four-level quantum source, although the two product states are not orthogonal to each other, both pass the above test with probability zero. Bob can extract all Bell pairs without knowing which product state the source sent.

In an optimal ensemble, the qubit marginal of every entangled component is full-rank.
When another component is mixed in with weight $u$, the entropy on the qubit side changes only by $O(u)$.
Therefore, if the original state is reversible, the contribution of order $u\log_2(1/u)$ in the joint entropy must be entirely compensated by the entropy increase on Bob's side.

When the local dimensions of both parties are greater than $2$, an entangled pure state may leave unoccupied levels on both sides. In this case, even if the rank of the mixed state is only $2$, terms of order $u\log_2(1/u)$ may appear in the marginal entropies of both parties. Comparing only the coefficients of these terms is no longer sufficient to derive Eq.~\eqref{eq:projection}.

\partitle{Note added}
After completing this work, we learned that Dong et al.~\cite{DongReversibility} independently obtained the same classification of reversible qubit--qudit states by applying the Rains bound to two copies. They also constructed an $11\times34$ reversible state that does not have the LOCC-flagged property. Our proof uses classical extensions of a single copy and further shows that, for qubit--qudit states, the two equalities $E_{\mathrm{sq}}=E_{\mathrm F}$ and $E_{\mathrm{sq}}^{\mathrm c}=E_{\mathrm F}$ are each equivalent to reversibility.

\appendix
\renewcommand{\theHsection}{app.\Alph{section}}
\renewcommand{\theHequation}{app.\Alph{section}.\arabic{equation}}

\section{A lower bound on the loss}
\label{app:loss}
Alice and Bob hold a qubit and a $d$-level system, respectively. For any unit vector $\psi_i$, write $\Psi_i=\proj{\psi_i}$ and $e(\psi_i)=S((\Psi_i)_A)$. All entropies are in bits, and $h_2$ denotes the binary entropy.

Fix an optimal ensemble $\rho=\sum_l p_l\Psi_l$ attaining $E_{\mathrm F}(\rho)$, where $p_l>0$.
Choose two distinct indices $i,j$, requiring $\psi_i$ to be entangled.
Let $e_l=e(\psi_l)$, $a=\min(p_i,p_j)$, and $L=-\log_2\lambda_{\min}((\Psi_i)_A)$.
Let $P_i$ be the orthogonal projection onto $\supp\bigl((\Psi_i)_B\bigr)$, let $Q_i=I_A\otimes P_i$, and write [see Eqs.~\eqref{eq:rb} and~\eqref{eq:defect}]
\begin{equation}
 \begin{aligned}
 r&=1-|\langle \psi_i\mid \psi_j\rangle|^2,\\
 b&=\|(I-Q_i)\psi_j\|^2,\\
 \Delta&=r-b=\|(Q_i-\Psi_i)\psi_j\|^2 .
 \end{aligned}
 \label{ap:eq:param}
\end{equation}
The two marginals of $\Psi_i$ have the same nonzero eigenvalues, and $1\le L<\infty$.
For $0<u\le1/2$, take parts of weights $a(1-u)$ and $au$ from the $i$-th and $j$-th components of the original decomposition, respectively, and merge them into $a\omega$, where $\omega=\omega_u=(1-u)\Psi_i+u\Psi_j$.
This yields a decomposition allowed when computing $E_{\mathrm{sq}}^{\mathrm c}$~\cite{Yang,CW}.
Therefore
\begin{equation}
 \begin{aligned}
 &E_{\mathrm F}(\rho)-E_{\mathrm{sq}}^{\mathrm c}(\rho)\\
 &\quad\ge a\left[(1-u)e_i+u e_j-\tfrac12 I(A:B)_\omega\right].
 \end{aligned}
 \label{ap:eq:merge}
\end{equation}

By nonnegativity of the relative entropy of $\omega_A$ with respect to $(\Psi_i)_A$,
\begin{equation}
 S(\omega_A)\le-\Tr\omega_A\log_2[(\Psi_i)_A]\le(1-u)e_i+uL .
 \label{ap:eq:alice}
\end{equation}
Let $X=P_i\omega_B P_i$ and $Y=(I-P_i)\omega_B(I-P_i)$.
Applying unitary conjugation to $\omega_B$ by $I$ and $2P_i-I$, respectively, and then taking their arithmetic average gives exactly $X+Y$.
By concavity of entropy,
\begin{equation}
 \begin{aligned}
 S(\omega_B)&\le h_2(ub)+(1-ub)S\big(X/(1-ub)\big)\\
 &\quad{}+ubS\big(Y/(ub)\big).
 \end{aligned}
 \label{ap:eq:pinch}
\end{equation}
When $b=0$, omit the last term.
When $b>0$, since $\operatorname{rank} Y\le2$, the last term is at most $ub$.
On the subspace $\operatorname{ran}P_i$, applying nonnegativity of relative entropy again gives
\begin{equation}
 \begin{aligned}
 (1-ub)S\big(X/(1-ub)\big)&\le -\Tr X\log_2[(\Psi_i)_B]\\
 &\le (1-u)e_i+u(1-b)L .
 \end{aligned}
 \label{ap:eq:inside}
\end{equation}
Combining this with $L\ge1$, we obtain $S(\omega_B)\le h_2(ub)+(1-u)e_i+uL$.
The Gram matrix of the vectors $\sqrt{1-u}\,\psi_i$ and $\sqrt u\,\psi_j$ has determinant $u(1-u)r$ and trace $1$.
Let $z$ be its smaller eigenvalue; then $u(1-u)r\le z\le u$.
Since $S(\omega)=h_2(z)$, Eq.~\eqref{ap:eq:merge} gives
\begin{equation}
 \begin{aligned}
 &E_{\mathrm F}(\rho)-E_{\mathrm{sq}}^{\mathrm c}(\rho)\\
 &\quad\ge\frac a2\left[h_2(z)-h_2(ub)-2u(L-e_j)\right].
 \end{aligned}
 \label{ap:eq:finite}
\end{equation}

When $\Delta>0$, take
\begin{equation}
 u_*=\min\left\{\frac{\Delta}{2},\,\frac{1}{1+2^{(4L+2)/\Delta}}\right\}.
 \label{ap:eq:u}
\end{equation}
Let $u=u_*$; from the lower bound on $z$ we obtain $z-ub\ge u(\Delta-ur)\ge u\Delta/2$.
Since the derivative of the binary entropy is monotonically decreasing and $ub\le z\le u<1/2$, we have
\begin{equation}
 \begin{aligned}
 h_2(z)-h_2(ub)&\ge(z-ub)\log_2\frac{1-u}{u}\\
 &\ge u(2L+1).
 \end{aligned}
 \label{ap:eq:deriv}
\end{equation}
By continuity, the above inequality still holds when $b=0$.
Combining Eqs.~\eqref{ap:eq:finite} and~\eqref{ap:eq:deriv}, and using $E_{\mathrm D}\le E_{\mathrm{sq}}^{\mathrm c}$ together with the equality $E_{\mathrm C}=E_{\mathrm F}$ in~\cite{AF,Goel}, we obtain
\begin{equation}
 \begin{aligned}
 E_{\mathrm C}(\rho)-E_{\mathrm D}(\rho)&\ge E_{\mathrm F}(\rho)-E_{\mathrm{sq}}^{\mathrm c}(\rho)\\
 &\ge \frac{a u_*}{2}(1+2e_j)>0 .
 \end{aligned}
 \label{ap:eq:gap}
\end{equation}
Once the weights of the components in the ensemble are fixed, the above lower bound tends to zero as $\Delta\to0^+$ or as $\psi_i$ approaches a product state ($L\to\infty$).

\section{A qubit--qutrit cost threshold}
\label{app:threshold}
The state prepared by the quantum source discussed in the main text [Eq.~\eqref{eq:example}] is
\begin{equation}
 \begin{aligned}
 \rho_\theta&=p\proj\Phi+(1-p)\proj{v_\theta},\\
 \ket\Phi&=(\ket{00}+\ket{11})/\sqrt2,\\
 \ket{v_\theta}&=\ket0(\cos\theta\ket2+\sin\theta\ket1),
 \end{aligned}
 \label{ap:eq:source}
\end{equation}
where $0<p<1$ and $0\le\theta\le\pi/2$.
In any pure-state decomposition of $\rho_\theta$, every state vector can be written as $\ket x=\alpha\ket\Phi+\beta\ket{v_\theta}$, and the average value of $t=|\alpha|^2$ in this ensemble is $p$.
In the computational basis [see also Eq.~\eqref{eq:det}],
\begin{equation}
 \begin{gathered}
 \Tr_B\proj{x}=
 \begin{pmatrix}
  1-t/2 & \beta\alpha^*\sin\theta/\sqrt2\\
  \alpha\beta^*\sin\theta/\sqrt2 & t/2
 \end{pmatrix},\\
 4\det(\Tr_B\proj{x})=t^2+2t(1-t)\cos^2\theta .
 \end{gathered}
 \label{ap:eq:det}
\end{equation}
Write $s=\sin^2\theta$, $\xi=1-t$, and $f(y)=1-h_2((1+y)/2)$.
Let $y$ denote the difference between the two eigenvalues of the reduced qubit state (the larger minus the smaller). Then
\begin{equation}
 y^2=2s\xi+(1-2s)\xi^2,\qquad e(x)=1-f(y).
 \label{ap:eq:polar}
\end{equation}
Since $f'(y)=\operatorname{arctanh}(y)/\ln2$, the power-series expansion of $f$ starts with the $y^2$ term, contains only even powers, and all coefficients are positive.
By the monotone convergence theorem, the sum of these coefficients is $f(1)=1$.
Therefore $f(y)\le y^2$, which yields the elementary entropy inequality used in the main text.

\subsection{The exact threshold}
With $\xi$ fixed, $y$ is monotonically nondecreasing in $s$.
Therefore, to prove that $e(x)\ge t$ when $s\le\ln2$, it suffices to prove that $f(y)\le\xi$ at $s=\ln2$.
Let $c=2\ln2$ and $d_0=c-1$.
At this point, as $\xi$ increases from $0$ to $1$, $y^2=c\xi-d_0\xi^2$ also increases monotonically from $0$ to $1$.
Solving for $\xi$ gives $\xi=g(y)=(c-\sqrt{c^2-4d_0 y^2})/(2d_0)$.
We now prove that $f-g$ has only one local minimum point on $[0,1]$.

Let $\kappa=4d_0/c^2$.
For $0<y<1$, differentiating and expanding in power series gives
\begin{equation}
 \begin{aligned}
 \frac{\ln2}{y}\,[f'(y)-g'(y)]
 &=\frac{\operatorname{arctanh}y}{y}-\frac{1}{\sqrt{1-\kappa y^2}}\\
 &=\sum_{n\ge1}\frac{1-R_n}{2n+1}\,y^{2n},
 \end{aligned}
 \label{ap:eq:series}
\end{equation}
where $R_n=(2n+1)\binom{2n}{n}(\kappa/4)^n$.
Note that $2/3<\kappa<1$ and $R_0=1$.
The ratio of adjacent terms,
\[
 \frac{R_{n+1}}{R_n}=\kappa\frac{2n+3}{2n+2},
\]
decreases monotonically from $3\kappa/2>1$ and tends to $\kappa<1$.
Therefore, $R_n$ first increases, then decreases, and tends to zero.
Thus the coefficients of the series in Eq.~\eqref{ap:eq:series} change sign exactly once, namely from negative to positive.

Let $k$ be the smallest index satisfying $R_k<1$.
Divide the above series by $y^{2k}$.
Then, among the terms with negative coefficients, the powers of $y$ are all negative, whereas among the terms with positive coefficients, the powers of $y$ are all nonnegative.
Since the series converges absolutely on $(0,1)$, term-by-term comparison shows that the resulting function is strictly increasing on this interval.
On the other hand, the right-hand side of Eq.~\eqref{ap:eq:series} is negative as $y$ approaches zero, and tends to $+\infty$ as $y\to1^-$.
Therefore, $f-g$ first decreases and then increases.
Since it vanishes at both endpoints, when $s=\ln2$ we have $f(y)\le g(y)=\xi$.
This proves that for all $s\le\ln2$, we have $e(x)\ge t$.
Taking the weighted average over the components of the ensemble gives $E_{\mathrm F}(\rho_\theta)\ge p$, and the decomposition in Eq.~\eqref{ap:eq:source} attains exactly this lower bound.

When $s>\ln2$, in the limit $\xi\to0^+$ we have $f(y)=(s/\ln2)\xi+O(\xi^2)$.
Choose $t$ sufficiently close to $1$ such that $p<t<1$ and $e(x)<t$.
Assign weight $p/(2t)$ to each of the two state vectors $\sqrt t\,\Phi\pm\sqrt{1-t}\,v_\theta$, and assign the remaining weight $1-p/t$ to $v_\theta$.
Since the cross terms cancel, these three states form a pure-state decomposition of $\rho_\theta$ whose average entanglement is $pe(x)/t<p$.
Therefore, beyond the critical value, we have $E_{\mathrm C}\le E_{\mathrm F}<p$.
When $s\le\ln2$, $E_{\mathrm C}=E_{\mathrm F}$~\cite{AF,Goel} gives $E_{\mathrm C}(\rho_\theta)=p$.

\subsection{Relation to earlier optimality criteria}
Let $V\ket0=\ket{v_\theta}$ and $V\ket1=\ket\Phi$.
Taking the convex roof extension of the output entropy of the channel $Z\mapsto\Tr_B(VZV^\dagger)$, its value at $\operatorname{diag}(1-p,p)$ is $E_{\mathrm F}(\rho_\theta)$.
Comparing Eq.~\eqref{ap:eq:det} with Eq.~(23) in the arXiv version of Hellmund and Uhlmann~\cite{HU} yields the corresponding channel parameters $(\alpha_{\mathrm H},\gamma_{\mathrm H},\beta_{\mathrm H})=(1,1/2,\sqrt{s/2})$.
In their phase diagram, Eq.~(44) of Ref.~\cite{HU} gives the boundary between phase~II and phase~III, $\beta_{\mathrm H}=\beta_2$.
Taking $x_{\mathrm H}=2\alpha_{\mathrm H}-1=1$ and $y_{\mathrm H}=2\gamma_{\mathrm H}-1=0$, and adopting the convention $0\ln0=0$, continuity gives
\[
 \frac{s}{2}=\beta_2^2=\lim_{y_{\mathrm H}\to0}\frac{y_{\mathrm H}\ln[(1-y_{\mathrm H})/2]}{\ln[(1-y_{\mathrm H})/(1+y_{\mathrm H})]}=\frac{\ln2}{2}.
\]

This critical value can also be obtained from another perspective.
Take a purification of the quantum state in Eq.~\eqref{ap:eq:source} as $\sqrt{1-p}\ket{v_\theta}\ket0_E+\sqrt p\ket\Phi\ket1_E$.
By the Koashi--Winter relation~\cite{KW}, $E_{\mathrm F}(\rho_\theta)$ equals the minimum achievable value of the average entropy of the conditional state of $A$ over all positive operator-valued measures (POVMs) on $E$.
The reduced state on $AE$ is an $X$ state. From Eq.~(4.3) in Sabapathy and Simon~\cite{SS}, the parameters of its steering ellipsoid are $a_x=a_y=\sqrt{s/2}$ and $a_z=z_c=1/2$.
The endpoint of Alice's Bloch vector lies strictly between the two poles, $0<z_I=1-p<1$.
Performing a vertical measurement in the computational basis of $E$ gives exactly the ensemble used by the quantum source.
The entropies corresponding to the two poles are $1$ and $0$, respectively; from Eq.~(6.3) of that paper and continuity one obtains $X(0)=1/\ln2$. Therefore, the critical condition given by Eq.~(6.5) of that paper is $(a_x^V)^2=1/[2X(0)]=(\ln2)/2$.
For when the ensemble used by the quantum source is optimal, these two criteria give the same critical value $s=\ln2$.
Using $E_{\mathrm C}=E_{\mathrm F}$~\cite{AF,Goel}, one then obtains the critical condition for the entanglement cost in Eq.~\eqref{eq:threshold} of the main text.

\subsection{The loss at fixed cost}
When $0<s\le\ln2$, the ensemble in Eq.~\eqref{ap:eq:source} is optimal.
Take $\psi_i=\Phi$ and $\psi_j=v_\theta$; then $Q_i v_\theta=\sin\theta\ket{01}$, so $\Delta=s$ in Eq.~\eqref{ap:eq:param}.
At this point, the parameters in Eq.~\eqref{ap:eq:finite} are $L=1$, $e_j=0$, $z=u$, and $b=1-s$, respectively.
Taking $u=(1+2^{3/s})^{-1}$, concavity of $h_2$ gives $h_2(u)-h_2(u(1-s))\ge us\,h_2'(u)=3u$.
Therefore
\begin{equation}
 p-E_{\mathrm D}(\rho_\theta)\ge\frac{\min(p,1-p)}{2(1+2^{3/s})}.
 \label{ap:eq:sourcegap}
\end{equation}
As $\theta\to0$, this distillation loss tends to zero.
Indeed, $S(\rho_\theta)=h_2(p)$, and $S((\rho_0)_B)=h_2(p)+p$.
By the hashing bound~\cite{DW}, $0\le p-E_{\mathrm D}(\rho_\theta)\le S((\rho_0)_B)-S((\rho_\theta)_B)$.
By continuity of entropy, the rightmost side tends to zero as $\theta\to0$.

\section{A common qubit marginal}
\label{app:marginal}
Fix an optimal ensemble, and denote by $V_\tau$ the subspace spanned by all components whose qubit marginal is the same full-rank state $\tau$.
If $E_{\mathrm{sq}}^{\mathrm c}=E_{\mathrm F}$, then Lemma~\ref{lem:projection} gives [see Eq.~\eqref{eq:span}]
\begin{equation}
 \Tr_B\ket y\!\bra x=\langle x\mid y\rangle\tau,\qquad x,y\in V_\tau .
 \label{ap:eq:scalar}
\end{equation}
Indeed, if $x=\sum_i c_i\psi_i$ and $y=\sum_j d_j\psi_j$, then the left-hand side above is $\sum_{ij}c_i^*d_j\langle \psi_i\mid \psi_j\rangle\tau$.
Even if the state vectors in the ensemble are linearly dependent, regardless of how the expansions of $x$ and $y$ are chosen, the coefficient in front of $\tau$ is always equal to $\langle x\mid y\rangle$.

Every unit vector in $V_\tau$ has qubit marginal $\tau$.
By the no-hiding argument~\cite{BP,GG}, all remaining degrees of freedom lie on Bob's side.
Let $r_\tau=\dim V_\tau$, choose an orthonormal basis $\{f_k\}_{k=1}^{r_\tau}$ of $V_\tau$, and write $\tau$ in its eigenbasis as $\tau=\sum_{a=0}^1\lambda_a\proj a$.
Define
\begin{equation}
 \ket{b_{ak}}=\lambda_a^{-1/2}(\bra a\otimes I_B)\ket{f_k}.
 \label{ap:eq:vectors}
\end{equation}
Taking the corresponding matrix elements on both sides of Eq.~\eqref{ap:eq:scalar} gives
\begin{equation}
 \langle b_{ak}\mid b_{cl}\rangle
 =\frac{\bra c(\Tr_B\ket{f_l}\!\bra{f_k})\ket a}
        {\sqrt{\lambda_a\lambda_c}}=\delta_{ac}\delta_{kl}.
 \label{ap:eq:orth}
\end{equation}
Therefore, $W:\ket a_{B'}\ket k_F\mapsto\ket{b_{ak}}_B$ is an isometry from $B'\otimes F$ to $B$, where $B'$ is a qubit and $F$ is an $r_\tau$-level system.
The image of $W$ is exactly the total subspace occupied by this group of components on $B$.
Let $\ket{\phi_\tau}=\sum_a\sqrt{\lambda_a}\ket a_A\ket a_{B'}$; then
\begin{equation}
 \ket{f_k}=(I_A\otimes W)(\ket{\phi_\tau}\otimes\ket k_F).
\end{equation}
In particular, any positive operator $R_\tau$ supported on $V_\tau$ can be written as
\begin{equation}
 \begin{aligned}
 R_\tau&=(I_A\otimes W)(\proj{\phi_\tau}\otimes M_\tau)(I_A\otimes W^\dagger),\\
 M_\tau&=\sum_{k,l}\bra{f_k}R_\tau\ket{f_l}\ket k\!\bra l ,
 \end{aligned}
 \label{ap:eq:tensor}
\end{equation}
where $\Tr M_\tau=\Tr R_\tau$.
Diagonalizing $M_\tau$ yields the required mutually orthogonal supports on $B$.
This conclusion still holds even if the two Schmidt coefficients are equal or the eigenvalues of $M_\tau$ are degenerate.

When $\dim V_\tau\ge3$, after suitable local unitaries, $V_\tau$ can be written in the form given by Eq.~(13) of Ref.~\cite{Liu}.

\subsection{A nonorthogonal optimal ensemble}
Let $\Phi$ be a Bell vector on $AB'$, and let $\ket+=(\ket0+\ket1)/\sqrt2$.
Consider the quantum state
\begin{equation}
 \rho=\proj\Phi_{AB'}\otimes\tfrac12(\proj0+\proj+)_{F},
 \label{ap:eq:nonorth}
\end{equation}
where the inner product of the two states $\ket0$ and $\ket+$ on $F$ is $1/\sqrt2$.
After discarding $F$, Alice and Bob still share $1$ ebit of entanglement, so the above ensemble is optimal.
Bob can read out the label in the spectral decomposition by measuring $F$.
However, even with a joint measurement on the whole system, the two pure states in the original ensemble cannot be perfectly distinguished.

\subsection{Degeneracies across groups}
Take two entangled state vectors $\psi_1,\psi_2$ whose supports on $B$ are mutually orthogonal, while their corresponding qubit marginals $\tau_1,\tau_2$ are different.
Mixing them with equal probability yields a mixed state for which one may choose $f_\pm=(\psi_1\pm\psi_2)/\sqrt2$ as eigenvectors.
However, $\Tr_B\ket{f_+}\!\bra{f_-}=(\tau_1-\tau_2)/2\ne0$.
Thus, if vectors from different groups are superposed when choosing an eigenbasis, the original orthogonality of the blocks on $B$ may be concealed.

\section{Tests on the density matrix}
\label{app:tests}
If $\rho$ has a direct-sum decomposition on Bob's side, $\rho=\bigoplus_{B,l}w_l\rho_l$ with $w_l>0$, then by local orthogonality~\cite{HHH,Kim} and convexity of $E_{\mathrm{sq}}^{\mathrm c}$,
\begin{equation}
 \begin{aligned}
 E_{\mathrm F}(\rho)&=\sum_l w_lE_{\mathrm F}(\rho_l),\\
 E_{\mathrm{sq}}^{\mathrm c}(\rho)&\le\sum_l w_lE_{\mathrm{sq}}^{\mathrm c}(\rho_l).
 \end{aligned}
 \label{ap:eq:split}
\end{equation}
Merging the ensembles of the individual $\rho_l$ according to the weights $w_l$ yields upper bounds on these two quantities.
To prove the reverse inequality for $E_{\mathrm F}$, let Bob perform the projective measurement defined by the blocks on each component of an optimal ensemble for $\rho$.
By concavity of entropy on Alice's side, the average entanglement of the conditional states after the measurement does not exceed $E_{\mathrm F}(\rho)$.
Conditioning on each measurement outcome gives an ensemble that provides a pure-state decomposition of the corresponding $\rho_l$; hence equality holds.
Therefore
\[
 E_{\mathrm F}(\rho)-E_{\mathrm{sq}}^{\mathrm c}(\rho)\ge\sum_l w_l[E_{\mathrm F}(\rho_l)-E_{\mathrm{sq}}^{\mathrm c}(\rho_l)] .
\]
Since every term on the right-hand side is nonnegative, if the original state satisfies $E_{\mathrm{sq}}^{\mathrm c}=E_{\mathrm F}$, then every block also satisfies this equality.

\subsection{Commuting projections}
In a basis of Alice, consider the four matrices $\bra a\rho\ket b$.
If there exists a nontrivial projection on $\supp\rho_B$ that commutes with all four matrices, split the space into two parts according to its range and orthogonal complement.
This commutation condition is exactly the necessary and sufficient condition for the corresponding projective measurement to leave $\rho$ unchanged when the measurement outcome is ignored.
Repeat this procedure on each resulting subspace until no further decomposition is possible.
If $\rho$ is reversible, then by Eq.~\eqref{ap:eq:split}, every block obtained at the end satisfies $E_{\mathrm{sq}}^{\mathrm c}=E_{\mathrm F}$.
Every entangled block among them must be a pure state; otherwise, by Theorem~\ref{thm:reversible}, it could be decomposed further.
Conversely, if every block obtained at the end is either a pure state or a separable state, then merging all separable blocks yields the required decomposition.

\subsection{A canonical projection}
Let $N$ be the orthogonal projection onto the subspace corresponding to the negative eigenvalues of $\rho^{T_A}$ [see Eq.~\eqref{eq:neg}].
Let
\begin{equation}
 P=2\Tr_A N,\qquad K=I_A\otimes P,\qquad X=K\rho K.
 \label{ap:eq:projection}
\end{equation}
$\rho$ is reversible if and only if the following three conditions hold simultaneously.
\begin{enumerate}
 \setlength{\itemsep}{1pt}\setlength{\parskip}{1pt}
 \item $P^2=P$, and $[K,\rho]=0$.
 \item $(I-K)\rho(I-K)$ is separable; the zero operator is also allowed.
 \item If $X\ne0$, take an isometry $V$ whose range is $\supp X$.
 The following four Hermitian matrices
 \begin{equation}
 V^\dagger X V,\qquad V^\dagger(\sigma_\ell\otimes I_B)V\quad(\ell=x,y,z)
 \label{ap:eq:pauli}
 \end{equation}
 pairwise commute, where $\sigma_x,\sigma_y,\sigma_z$ are the Pauli matrices.
\end{enumerate}

We first prove necessity.
In the Schmidt basis, write the state vector corresponding to an arbitrary entangled block as $\sqrt{t}\ket{a_0 b_0}+\sqrt{1-t}\ket{a_1 b_1}$.
After partial transposition, this pure state has exactly one negative eigenvalue; before multiplying by the weight of that block, its value is $-\sqrt{t(1-t)}$.
The corresponding eigenvector is $(\ket{a_0^* b_1}-\ket{a_1^* b_0})/\sqrt2$, whose marginal on $B$ is $\tfrac12 P_{\operatorname{span}\{b_0,b_1\}}$.
Here the complex conjugation is taken in the basis used to define the transpose on Alice's side.
Since the separable block has no negative eigenvalue after partial transposition, $P$ projects exactly onto the total subspace occupied by all entangled blocks on $B$.
Mapping the state vectors corresponding to the individual pure entangled blocks through $V^\dagger$ gives a common eigenbasis of the four matrices in Eq.~\eqref{ap:eq:pauli}.

Conversely, choose a common orthonormal eigenbasis of these four matrices, and denote by $v_j$ the images of the basis vectors under $V$.
These vectors form an eigenbasis of $X$ on its support.
Since the Pauli matrices together with the identity span the entire space of matrices on a qubit, for $i\ne j$ and any matrix $H$, we have $\bra{v_i}(H\otimes I_B)\ket{v_j}=0$.
Therefore $\Tr_B\ket{v_j}\!\bra{v_i}=0$, i.e., the supports of different $v_j$ on $B$ are mutually orthogonal.
Combining Conditions~1 and~2 and assigning any product-state vectors that may appear to the remaining separable part then yields the required decomposition.
If $X=0$, Conditions~1 and~2 directly imply that $\rho$ is separable.

If the above three conditions all hold and $w=\Tr X>0$, let $\eta=X/w$.
Since the blocks are mutually orthogonal on Bob's side, the classical entropy of the block probability distribution cancels exactly when the following two entropy terms are subtracted, and hence
\begin{equation}
 E_{\mathrm D}(\rho)=E_{\mathrm C}(\rho)=w\,[S(\eta_B)-S(\eta)] .
 \label{ap:eq:rate}
\end{equation}
When $w=0$, both rates are zero.
To achieve a rate of $1$ ebit per copy, one must have $w=1$, and every block of nonzero weight must be a maximally entangled pure state~\cite{Li}.

\subsection{Separability of the remainder}
Condition~1 gives $\Tr[(I-K)N]=\Tr[(I_B-P)P]/2=0$.
Since $N$ and $I-K$ are both orthogonal projections, $(I-K)N=0$.
Taking the partial transpose on $A$ commutes with compression onto a subspace on $B$, and therefore
\begin{equation}
 [(I-K)\rho(I-K)]^{T_A}=(I-K)\rho^{T_A}(I-K)\ge0.
\end{equation}
If $N\ne0$ and $d\le5$, then $\operatorname{rank} P=2\operatorname{rank} N\ge2$, and at most three levels remain on Bob's side.
In this dimension, positive partial transpose (PPT) is already sufficient to guarantee separability~\cite{PPT}.
If $N=0$, Condition~2 reduces to determining whether $\rho$ itself is separable.

In higher dimensions, take an arbitrary qubit--qudit PPT state $\gamma$.
Add two levels on Bob's side, use them together with Alice to form a Bell pair, and construct the mixed state $\tfrac12\proj\Phi\oplus_B\tfrac12\gamma$.
This state satisfies Conditions~1 and~3, and it is reversible if and only if $\gamma$ is separable.
Therefore, even if only states with negative partial transpose are considered, being able to decide their reversibility would allow one to decide the separability of all qubit--qudit PPT states.

\section{Local flags and communication}
\label{app:flags}
The publicly announced measurement outcomes may be finite in number or countably infinite.
Since a separable block can always be decomposed into a mixture of finitely many pure product states, the construction below requires only finitely many public outcomes.

To construct a flagging instrument~\cite{CFH} for the state in Eq.~\eqref{eq:form} of the main text, let $K_k=I_A\otimes P_{B_k}$, and when $q_0>0$, write $\sigma_0=\sum_s t_s\proj{a_s b_s}$.
For an arbitrary input $Z$, define
\begin{equation}
 \begin{aligned}
 \mathcal L_k(Z)&=K_k Z K_k\qquad(k\ge1),\\
 \mathcal L_{0s}(Z)&=t_s\,\Tr(K_0Z)\proj{a_s b_s}.
 \end{aligned}
 \label{ap:eq:instrument}
\end{equation}
If the measurement outcome is $k\ge1$, Bob tells $k$ to Alice.
If the measurement outcome is $0$, Bob randomly selects $s$ according to the probability distribution $\{t_s\}$, tells Alice $(0,s)$, and the two parties then prepare $\ket{a_s b_s}$.
If $q_0=0$, then for the unoccupied levels in $B_0$, choose a fixed pure product state as the output.
The above maps are all completely positive maps, and their sum is a trace-preserving channel that leaves $\rho$ invariant.

Conversely, the pure states output by any flagging instrument form an ensemble of $\rho$.
Group outputs with the same label into one group and perform entanglement concentration~\cite{BBPS} on each group separately; the resulting distillation rate is the average entanglement of this ensemble, and this average is an upper bound on $E_{\mathrm F}$.
If there are countably infinitely many labels, discard the tail of total probability $\epsilon$; the average entanglement loss per copy is at most $\epsilon$ ebits.

\subsection{Preservation of the average state}
Bob's measurement leaves $\rho$ unchanged when the measurement outcome is ignored if and only if $\rho$ has a block-diagonal structure with respect to the measurement subspaces.

Suppose the rank of $\rho$ is $2$, and its support is spanned by $\Phi$ and $v_0=\ket{02}$ [see Eq.~\eqref{ap:eq:source}].
Testing whether Bob's system lies in level $2$ yields either $v_0$ or $\Phi$ after the measurement, but the original coherence between the two is also destroyed.
Since $v_0$ is the only product ray in this subspace, if $\rho$ is reversible, its orthogonal blocks can only consist of $\Phi$ and $v_0$, and hence one must have $\bra\Phi\rho\ket{v_0}=0$.

\subsection{Direction of classical communication}
\label{app:direction}
Introduce another qutrit $\widetilde B$; then the erasure state $\rho_{\mathrm{er}}$~\cite{BDS} is exactly the marginal on $AB$ of the following tripartite state:
\begin{equation*}
 \tfrac12\big(\proj{\Phi}_{AB}\otimes\proj2_{\widetilde B}+\proj{\Phi}_{A\widetilde B}\otimes\proj2_B\big).
\end{equation*}
Bob identifies the Bell block with probability $1/2$.
If only Alice is allowed to send messages, then both receivers can implement the same channel according to the message broadcast by Alice.
Regardless of how many copies are used, this operation preserves the symmetry between the two receivers.
If even one Bell pair could be distilled with error tending to zero, then taking a convergent subsequence from the sequence of output states of the three qubits would yield, in the limit, a symmetric extension of a Bell pair.
However, a Bell pair is a pure state, and any extension of it must be a product state with respect to the bipartition $AB:\widetilde B$, contradicting the above symmetry.

\section{Nondestructive readout}
\label{app:readout}
In Eq.~\eqref{ap:eq:source}, take $p=1/2$ and $\theta=0$.
On the branch preparing a product state, let the quantum source select $\ket u=\ket{02}$ or $\ket v=(\ket0+\ket1)(\ket2+\ket3)/2$ with equal probability.
The resulting $2\times4$ state is
\begin{equation}
 \rho_*=\tfrac12\proj{\Phi}+\tfrac14\proj{u}+\tfrac14\proj{v}.
 \label{ap:eq:star}
\end{equation}
The projection operator $Q_\Phi=I_A\otimes(\proj0+\proj1)_B$ annihilates both $u$ and $v$.
Bob can extract all Bell pairs, and therefore $E_{\mathrm D}(\rho_*)=E_{\mathrm C}(\rho_*)=E_{\mathrm F}(\rho_*)=1/2$.
Appendix~\ref{app:flags} gives a protocol that generates a public flag~\cite{CFH}.

Since $\langle u\mid v\rangle=1/2$, the nonzero eigenvalues of $\rho_*$ are $1/2$, $3/8$, and $1/8$, all nondegenerate.
Pure states that can be perfectly distinguished must be pairwise orthogonal, so the only candidate is the spectral ensemble consisting of the eigenvector $\Phi$ and the following two vectors:
\begin{equation}
 \ket{w_+}=(\ket u+\ket v)/\sqrt3,\qquad
 \ket{w_-}=\ket u-\ket v .
\end{equation}
Choosing the basis $\ket2,\ket3$ on Bob's side, the coefficient matrices of $w_\pm$ are, respectively,
\begin{equation}
 M_+=\frac{1}{2\sqrt3}\begin{pmatrix}3&1\\1&1\end{pmatrix},\qquad
 M_-=\frac12\begin{pmatrix}1&-1\\-1&-1\end{pmatrix}.
\end{equation}
The determinants of the two matrices are $1/6$ and $-1/2$, respectively, so $w_-$ is a maximally entangled state.
If the preparation label could be read out by LOCC without disturbing the state, then from just the two components $\Phi$ and $w_-$, the two parties could distill, on average, at least $1/2+1/8$ ebit per copy, contradicting $E_{\mathrm D}(\rho_*)=1/2$.
Therefore, no pure-state ensemble of $\rho_*$ can realize the nondestructive discrimination proposed in Ref.~\cite{LT}, and naturally no pure-state decomposition satisfying local orthogonality exists~\cite{HHH}.

For reversible entangled states, the smallest dimension in which the above phenomenon can occur is $d=4$.
When $d=2$, all reversible entangled states are pure states.
When $d=3$, Bob can separate the pure entangled block individually.
For the remaining level on $B$, Alice can read out the spectral decomposition label of her qubit without disturbing the individual eigenstates.

\subsection{Single-copy coherent information}
\label{app:coherent}
Suppose a flagging instrument~\cite{CFH} produces a finite ensemble $\{p_j,\psi_j\}$.
Alice and Bob record the public measurement outcome $j$ in $F_A$ and $F_B$, respectively.
Since every conditional state is pure,
\[
 \begin{aligned}
 S(BF_B)&=H(\{p_j\})+\sum_j p_j e(\psi_j),\\
 S(AF_ABF_B)&=H(\{p_j\}).
 \end{aligned}
\]
When computing $I(AF_A\rangle BF_B)$, the Shannon entropy of the measurement outcomes cancels exactly, leaving the average entanglement of the ensemble.
Taking the partial trace over the two flag registers recovers the input state $\rho=\sum_j p_j\Psi_j$ and its original coherent information $I(A\rangle B)_\rho$.

For an arbitrary reversible qubit--qudit state $\rho$, the maximum coherent information achievable on a single copy is
\[
 \max_{\Lambda} I(A'\rangle B')_{\Lambda(\rho)}
 =E_{\mathrm D}(\rho)=E_{\mathrm C}(\rho),
\]
where $\Lambda:AB\to A'B'$ ranges over all deterministic LOCC channels acting on a single copy, and the dimensions of the output systems may be arbitrary finite numbers.
Using the alternative preprocessing described below, Bob needs to send at most one bit of classical information to Alice to attain this maximum.
Specifically, if a separable block exists, the two parties replace it by a fixed pure product state and then discard the record of the binary measurement.

For the full output state $\eta=\Lambda(\rho)$, the hashing bound~\cite{DW} gives
\[
 I(A'\rangle B')_\eta=S(\eta_{B'})-S(\eta)
 \le E_{\mathrm D}(\eta)\le E_{\mathrm D}(\rho).
\]
The last inequality holds because the two parties can apply $\Lambda$ to each input copy before distillation.

We now use the decomposition in Eq.~\eqref{eq:form} of the main text to show how this upper bound is attained.
When $q_0>0$, let $Q=I-K_0$, where $K_0$ is defined just before Eq.~\eqref{ap:eq:instrument}.
Bob performs the measurement $\{K_0,Q\}$ and informs Alice of the binary outcome.
If the outcome is zero, the two parties replace the original state by a fixed pure product state $\ket{ab}$, where $\ket b\in B_0$.
After discarding the measurement record, the resulting channel is
\[
 \mathcal T(Z)=QZQ+\Tr(K_0 Z)\proj{ab}.
\]
If $q_0=0$, one only needs to use the identity channel, and the two parties need not communicate.
In both cases, the supports on $B$ of the pure-state blocks of $\zeta=\mathcal T(\rho)$ are mutually orthogonal.
Denoting by $H(q)$ the Shannon entropy of the block weights, we have
\[
 \begin{aligned}
 S(\zeta)&=H(q),\\
 S(\zeta_B)&=H(q)+\sum_{k=1}^m q_k e(\phi_k).
 \end{aligned}
\]
Therefore, $I(A\rangle B)_\zeta$ is exactly the rate given in Eq.~\eqref{eq:rate} of the main text.

When $q_0>0$, the above replacement decreases $S(AB)$ by $q_0S(\sigma_0)$ and decreases $S(B)$ by $q_0 S(\Tr_A\sigma_0)$.
Therefore
\[
 \max_{\Lambda} I(A'\rangle B')_{\Lambda(\rho)}
 - I(A\rangle B)_\rho = q_0 S(A|B)_{\sigma_0}.
\]
Since $\sigma_0$ is separable, concavity of conditional entropy implies $S(A|B)_{\sigma_0}\ge0$.
When $q_0=0$, the increase in coherent information is zero.

\subsection{The four-level quantum source}
For $\rho_*$ in Eq.~\eqref{ap:eq:star}, take $B_0=\operatorname{span}\{\ket2,\ket3\}$ and choose $\ket{ab}$ in $\mathcal T$ to be $\ket{02}$; denote the resulting channel by $\mathcal V$.
Then
\begin{equation}
 \begin{aligned}
 \omega&=\mathcal V(\rho_*)=\tfrac12\proj\Phi+\tfrac12\proj{02},\\
 I(A\rangle B)_\omega&=S(\omega_B)-S(\omega)=\tfrac32-1=\tfrac12 .
 \end{aligned}
 \label{ap:eq:ci}
\end{equation}
This is exactly the state in Eq.~\eqref{ap:eq:source} with $p=1/2$ and $\theta=0$, with level $3$ unoccupied.
For the erasure state $\rho_{\mathrm{er}}$ in Appendix~\ref{app:direction}, identifying Bob's qutrit with levels $0,1,2$ gives $\mathcal V(\rho_{\mathrm{er}})=\mathcal V(\rho_*)=\omega$.
Both input states satisfy $q_0=1/2$, and their separable blocks are, respectively,
\[
 \begin{aligned}
 \sigma_0^{(*)}&=\tfrac12(\proj u+\proj v),\\
 \sigma_0^{(\mathrm{er})}&=(I_A/2)\otimes\proj2_B .
 \end{aligned}
\]

The vectors $u$ and $v$ have inner product $1/2$, while their two factors on $B$ have inner product $1/\sqrt2$.
Therefore, the largest eigenvalues of $\sigma_0^{(*)}$ and $(\sigma_0^{(*)})_B$ are $3/4$ and $(1+1/\sqrt2)/2$, respectively.
For $\rho_*$, the preprocessing increases the coherent information by $\tfrac12[h_2(3/4)-h_2((1+1/\sqrt2)/2)]\simeq0.105201$~bit.
For $\rho_{\mathrm{er}}$, since $S(A|B)_{\sigma_0^{(\mathrm{er})}}=1$, the corresponding increase is $1/2$~bit.

For $\eta=\Lambda(\rho_*)$, considering the hashing bounds in the two communication directions separately gives $\max\{0,I(A'\rangle B')_\eta,I(B'\rangle A')_\eta\}\le E_{\mathrm D}(\rho_*)$.
Equation~\eqref{ap:eq:ci} attains exactly this upper bound.
Combining this with $E_{\mathrm F}(\rho_*)=E_{\mathrm C}(\rho_*)$ shows that, for $\rho_*$, Eqs.~(5) and~(6) in the arXiv version of Ref.~\cite{Cornelio} both hold when $n=k=1$.

For the output state $\omega$ attaining the optimum, write Bob's basis vectors as $\ket{2f+j}_B=\ket j\ket f$, where $j,f=0,1$.
The bit $f$ is exactly the orthogonal local flag referred to in Eq.~(2) of Ref.~\cite{Cornelio}.
When $f=0$, the corresponding state is a Bell pair, while when $f=1$, it is a pure product state.
The input state $\rho_*$ admits no such representation; otherwise, reading out the flag alone would allow the pure-state components to be distinguished without disturbing them.
In proving Theorem~1, immediately after Eq.~(15), the arXiv version of Ref.~\cite{Cornelio} uses a strict inequality for the output state attaining the optimum.
However, for the $\omega$ here, the corresponding equality holds, namely $I(A\rangle B)_\omega=E_{\mathrm C}(\omega)=E_{\mathrm C}(\rho_*)=1/2$.

\end{document}